\documentclass[letterpaper,10pt]{article}
\usepackage{opticameet3}
\newcommand\authormark[1]{\textsuperscript{#1}}
\usepackage{amsmath,amssymb}
\usepackage{graphicx}
\usepackage[colorlinks=true,bookmarks=false,citecolor=blue,urlcolor=blue]{hyperref}
\usepackage{microtype}
\allowdisplaybreaks
\begin{document}

\title{Constrained Graph Learning of Receiver-DSP Dependencies in Hollow-Core Fiber Coherent Links}

\author{Lin Cheng\authormark{*}, Haipeng Zhang, Irene Macaluso, and Zhensheng Jia}
\address{CableLabs, Louisville, CO, 80027, USA}
\email{\authormark{*}l.cheng@cablelabs.com}

\begin{abstract}
We propose a domain-constrained analysis framework that uses perturbations to identify candidate receiver mechanisms in HCF coherent links. Comparisons with SMF reveal link-specific DSP responses and guide receiver design and diagnosis beyond scalar metrics.
\end{abstract}
\vspace{1em}

\section{Introduction}
Hollow-core fiber (HCF) is becoming practical for coherent transport: recent demonstrations report sub-0.1-dB/km loss, low latency, broad bandwidth, and field-relevant coherent interconnects \cite{petrovich2025,chen2025,dupas2026}. End-to-end metrics such as SNR, EVM, BER, or generalized mutual information (GMI) quantify recovered-signal quality but cannot identify which receiver stages are sensitive to optical stress, so they compare HCF with single-mode fiber (SMF) only incompletely. Chromatic-dispersion (CD) mismatch, timing recovery, equalizer memory, carrier-phase recovery (CPR), and receiver filtering can interact even when the final GMI is similar.

We analyze HCF receiver behavior with directed graphs, using SMF as a reference. Pairwise correlations are dominated by shared upstream drivers, and endpoint regression gives total setting effects but not how intermediate diagnostics depend on each other. On the other hand, a directed graph organizes these dependencies into candidate mechanisms and can recover stage order where it is partly unknown, as in black-box transceivers that expose telemetry but not their processing chain. We perturb the link with optical-filter detuning, a stress in reconfigurable coherent networks \cite{jain2023}, and the receiver with sweeps of four DSP settings, learn nonlinear graphs from the responses, and test the candidates they flag directly. The results point to which DSP settings to sweep and which diagnostics to monitor in HCF receivers, complementing performance-driven HCF DSP optimization \cite{li2026}.

\section{Experiment and formulation}

\begin{figure}[t]
\centering
\includegraphics[width=1\textwidth]{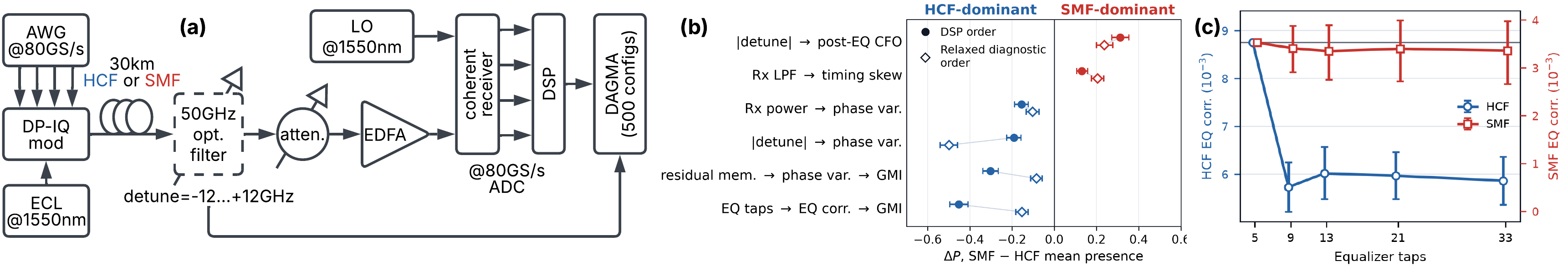}
\caption{(a) Setup.
HCF: NANF, 29.975 km, 0.079 dB/km at 1550 nm, \textless5-ps/(nm\,km) datasheet CD at 1550 nm (lab test near 3.3 ps/(nm\,km), on which the compensation grid is centered), 20.3-$\mu$m mode-field diameter. (b) SMF$-$HCF mean-presence differences $\Delta P$ for the contrasts that keep the same sign with $|\Delta P|\ge0.1$ under DSP order (circles), relaxed diagnostic order (diamonds), and 13-dB noise loading, and the same sign in at least six of eight fits to half of the recordings (blue/red arrows in Fig.~\ref{fig:mechanism}(a)); two are followed onward to GMI. Bars: 95\% bootstrap intervals over model configurations.
(c) Mean EQ corr.\ versus EQ taps under matched conditions (left axis HCF, right axis SMF, offset so both curves start at their five-tap levels); bars are 95\% bootstrap intervals of the change from five taps.}
\label{fig:setup}
\end{figure}

A fixed-frequency 30-GBd DP-16QAM signal was launched at $-5.2$ dBm into 30-km HCF or SMF [Fig.~\ref{fig:setup}(a)], followed by a nominally 50-GHz optical filter detuned from $-12$ to $+12$ GHz relative to the carrier (nine values). An attenuator, set at zero detuning to match receiver-EDFA input power near $-28$ dBm and then fixed within each link's measurement sequence, preserves detuning-induced power loss.
The receiver applies adjustable low-pass filtering (LPF), frequency-domain CD compensation, joint timing recovery, adaptive polarization equalization (CMA then MMA, 2 samples/symbol), fourth-power carrier-frequency-offset (CFO) estimation and compensation, blind-phase-search CPR (64 test phases), and reference-based GMI evaluation. We vary four DSP settings: accumulated-CD estimation error (\textbf{CD err}; seven values, $-170$ to $+170$ ps/nm), equalizer length (\textbf{EQ taps}; $\{5,9,13,21,33\}$), CPR window (\textbf{CPR win.}; three values, 33 to 97 symbols), and receiver LPF rolloff (\textbf{Rx LPF}; three values, 0.35 to 0.75). Measurements were randomized in time, alternating between links, and repeated. Each link thus yields 2,835(settings)$+$2,518(repeats)$=$5,353 independent recordings. Throughout the paper, bootstrap resampling keeps each setting-matched HCF/SMF pair together.

The graph has 13 variables: two physical/state variables, absolute filter detuning ($|\textbf{detune}|$) and measured receiver-EDFA input power (\textbf{Rx power}, a child of $|\mathrm{detune}|$); the four DSP settings; six diagnostics; and mean \textbf{GMI} over both polarizations. Memory/timing diagnostics are the memory before and after equalization (\textbf{pre-EQ mem.}, \textbf{residual mem.}; summed squared normalized autocorrelation over lags 1--10) and the absolute \textbf{timing skew} between the two received channels. EQ/carrier diagnostics are the magnitude of normalized correlation between the two equalizer outputs (\textbf{EQ corr.}), the absolute \textbf{post-EQ CFO} estimate before compensation, and the variance of the linearly detrended recovered phase (\textbf{phase var.}).

We learn directed graphs with nonlinear DAGMA \cite{bello2022}, adding an allowed-direction mask $M$, minimax-concave-penalty (MCP) sparsity on edge norms \cite{zhang2010}, and an unequal-variance likelihood:
\begin{equation}
\textstyle\widehat\theta=\arg\min_\theta\ \mu\big[\frac12\sum_{j=1}^{d}\log\big(\frac1n\|x_j-f_j(X;\theta)\|_2^2\big)+\lambda_1\sum_{i\ne j}\phi_\gamma(A_{ij})+\lambda_2\|\theta\|_2^2\big]+h(A;s).
\label{eq:model_loss}
\end{equation}
Neural network $f_j$ predicts variable $j$ from $n$ observations of $d$ variables. Edge magnitude $A_{ij}=M_{ij}\|w^{(1)}_{j\leftarrow i}\|_2$ is the norm of its first-layer weights from input $i$, with binary $M$ enforcing allowed directions; $h(A;s)=-\log\det(sI-A\circ A)+d\log s$ penalizes cycles ($\circ$: elementwise product); $\phi_\gamma(a)$ is the MCP, $a-a^2/(2\gamma)$ for $a\le\gamma$ and $\gamma/2$ otherwise, with strength $\lambda_1$; $\lambda_2$ regularizes network weights; and $\mu$, $s$ follow DAGMA's schedule.

We compare two constraint sets: \emph{DSP order}, which follows processing order and places physical/state variables and DSP settings upstream of diagnostics and GMI (63 free directed edges), and \emph{relaxed diagnostic order}, which frees the ordering among diagnostics to test sensitivity to it (79 free edges). HCF and SMF fits share 500 model configurations per analysis, varying $\lambda_1$, $\gamma$, $\lambda_2$, hidden width, learning rate, $\mu$ schedule, initialization, and seed; variables are standardized within each link. Mean edge presence, how often DAGMA selects edge $e$ for link $\ell$, $P_{\ell,e}=\sum_r q_rK^{-1}\sum_k I_{\ell k,e}(\tau_r)$ averages over $K$ configurations and 10 thresholds $\tau_r$ from 0.005 to 0.15, with weights $q_r$ normalized over logarithmic threshold intervals; indicator $I$ is one when the edge, or every edge along a path, exceeds $\tau_r$. The difference $\Delta P_e=P_{{\rm SMF},e}-P_{{\rm HCF},e}$ compares links by selection frequency, not effect size or direction: $\Delta P_e<0$ means $e$ is selected more often in HCF (HCF-dominant), $\Delta P_e>0$ more often in SMF.

\section{Results and receiver implications}
Both links recover essentially every condition, with median GMI of 3.990 (HCF) and 3.992 (SMF) and 5th--95th percentiles of 3.85--4.00 and 3.89--4.00. All DAGMA fits converge. SMF shows more frequently selected dependencies with carrier and timing diagnostics: $|\mathrm{detune}|\!\rightarrow$post-EQ CFO and Rx LPF$\rightarrow$timing skew
are SMF-dominant under both constraint sets (DSP and relaxed diagnostic order) [Fig.~\ref{fig:setup}(b)], but their paths onward to GMI are not link-specific.

HCF shows more frequently selected dependencies through the equalizer and carrier diagnostics: EQ taps$\rightarrow$EQ corr.$\rightarrow$GMI ($\Delta P=-0.452$), residual mem.$\rightarrow$phase var.$\rightarrow$GMI ($-0.303$), and $|\mathrm{detune}|$ and Rx power$\rightarrow$phase var.\ ($-0.191$, $-0.155$; read jointly, since the fixed attenuator couples the two) are HCF-dominant under both constraint sets.
Across recordings, EQ taps$\rightarrow$EQ corr.$\rightarrow$GMI also stays HCF-dominant in all recording resamples
and in all eight fits to half of the recordings (two random splits, two halves, without and with noise loading; $-0.23$ to $-0.51$).

\begin{figure}[t]
\centering
\includegraphics[width=0.99\textwidth]{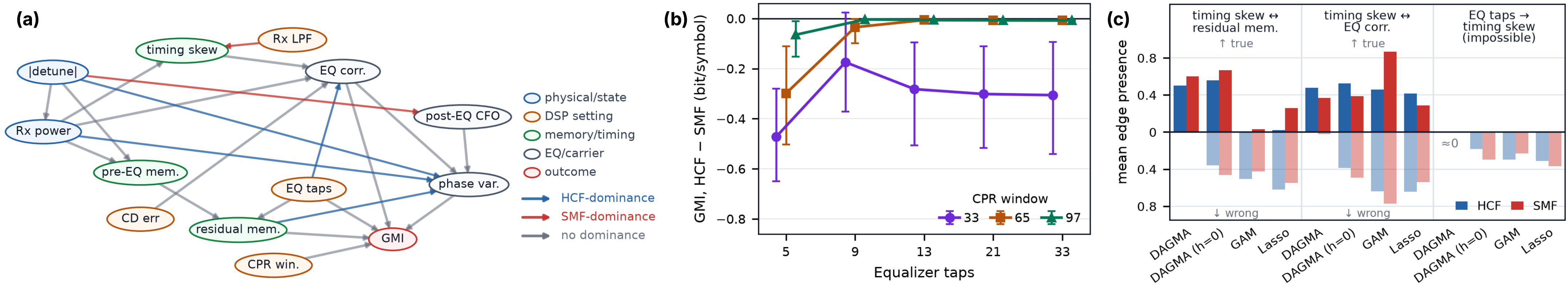}
\caption{(a) Selected DAGMA edges under DSP order; blue/red arrows are HCF/SMF-dominant edges that hold across constraint sets, 13-dB noise loading, and recording halves [plotted in Fig.~\ref{fig:setup}(b)]; gray arrows are dependencies DAGMA selects in both links or whose link difference is not robust.
(b) HCF$-$SMF GMI under 13-dB noise loading versus EQ taps for three CPR windows;
median over CD err and Rx LPF, with 95\% bootstrap intervals \textbf{over recording pairs}.
(c) Stage-order recovery with the timing-recovery position withheld; for the first two relations, bars above/below zero give the mean edge presence in the true/wrong direction; EQ taps$\rightarrow$timing skew is impossible because taps act after timing skew is measured. GAM and Lasso use 20 penalty strengths in place of model configurations, with each fit's edge strengths normalized to its strongest edge before thresholding; DAGMA ($h$=0) refits
without the acyclicity term.}
\label{fig:mechanism}
\end{figure}

We treat these graph contrasts as hypotheses and test them directly. Figure~\ref{fig:setup}(c) checks the inferred equalizer response in the sweep: from five to nine taps, HCF EQ corr.\ falls from 8.8 to $5.7\times10^{-3}$, more than in SMF (3.5 to $3.4\times10^{-3}$, near the $2.8\times10^{-3}$ expected for uncorrelated outputs over $\sim\!10^5$ symbols), and taps explain 62\% (95\% interval 49--75\%) of EQ corr.\ variance in HCF but 1.2\% (0.2--10\%) in SMF. The fall persists with doubled equalizer adaptation and at every CD err value ($-2.9$ to $-3.7\times10^{-3}$), arguing against under-convergence and residual CD as its cause.
Digital interventions at a reference setting (CD err 0, CPR win.\ 65, Rx LPF 0.5) support the route EQ taps$\rightarrow$residual mem.$\rightarrow$GMI that DAGMA selects in both links (mean path presence 0.69) [Fig.~\ref{fig:mechanism}(a)]: ISI injected on both equalizer outputs ($x[n]+a\,x[n-1]$) and dosed to change residual mem.\ as much as going from 5 to 33 taps reproduces 59--75\% of the 5-to-33-tap GMI gain.
Replaying do(EQ taps: $5\rightarrow33$), i.e., setting every five-tap evaluation to 33 taps and propagating the change through each fitted network with the evaluation's own residuals, shows the same route: holding residual mem.\ at its observed value removes 57--58\% of the predicted GMI gain in both links,
consistent with the interventions. EQ corr.\ thus marks the HCF equalizer response, while most of the tap-induced GMI gain runs through residual mem.; we read EQ taps$\rightarrow$EQ corr.$\rightarrow$GMI as a diagnostic dependency instead of the main route by which taps raise GMI.

Without added noise, GMI is near its 4-bit/symbol ceiling: its median rises only from 3.905/3.920 to 3.979/3.981 (HCF/SMF) between five and nine taps. To expose differences hidden by this ceiling, white Gaussian noise added to every recording (13 dB SNR per received sample, drawn independently per evaluation) lowers recovered SNR from 17.9 to 14.3 dB in both links, and HCF then trails SMF at the equalizer and carrier-phase stages flagged by the graph [Fig.~\ref{fig:mechanism}(b)]: with five taps and a 65-symbol CPR window, its median GMI is 0.30 lower
(82\% of matched pairs)
and, with a 33-symbol window, 0.28--0.31 lower at every length from 13 to 33 taps (100\%).
The digital interventions probe one operating point; held-out predictions test whether the learned graphs carry over to new recordings of the same links. We fit the graphs on half of the recordings, separately without and with noise loading, and replay interventions on the unseen half. For longer equalizers, do(EQ taps: $5\rightarrow33$), the graphs predict that HCF gains more GMI than SMF in 92--100\% of configurations; the measured extra gain of HCF over SMF is $+0.09$ to $+0.12$ without and $+0.20$ to $+0.21$ with noise loading. For a longer CPR window at 13 dB, do(CPR win.: $65\rightarrow97$), they predict a larger HCF gain in 95--98\% of configurations, with about the measured size ($+0.06$ to $+0.09$ predicted vs.\ $+0.04$ to $+0.07$ measured).
Noise loading thus shows that the equalizer and carrier-phase sensitivities DAGMA flags, hidden while GMI is near its ceiling, become HCF GMI penalties once SNR drops, and that the learned graphs anticipate them on unseen recordings.

Figure~\ref{fig:mechanism}(c) tests the case where part of the DSP order, and thus the conditioning set for regression, is unknown, as for a black-box transceiver: both directions between timing skew and the equalizer outputs are freed (66 free edges). Since EQ taps change the equalizer outputs but not timing skew, a joint acyclic fit can orient these relations, whereas per-node regression conditioned on the outputs picks up a spurious EQ-taps dependence. DAGMA draws both relations in the correct direction (0.37--0.60; reversed at most 0.02) and almost never the impossible EQ taps$\rightarrow$timing skew (0.002), also with the baselines' per-fit normalization (correct 0.24--0.37, reversed 0.01, impossible 0.002). Masked per-node spline group-Lasso (GAM) and linear Lasso instead favor the reversed residual mem.\ edge (0.42--0.62 vs.\ 0.00--0.26), draw both EQ corr.\ directions (0.29--0.87), and include the impossible edge (0.23--0.37); removing $h$ from DAGMA brings both failures back (reversed 0.36--0.49; impossible 0.18--0.30), so the orientation comes from acyclicity. Across resamples, DAGMA orients both relations correctly on both links in 81\% of fits and draws the impossible edge in 6\%, whereas GAM and Lasso never orient both correctly and draw it in 81--100\%. Recovering stage order is thus what the joint acyclic fit adds over per-node regression.

\section{Conclusion}
Although both links reach nearly identical GMI, domain-constrained graph learning over filter-detuning and DSP-setting perturbations localizes their differences to candidate receiver stages, which targeted tests then check. Candidate HCF dependencies run through the equalizer and carrier-phase recovery. The equalizer path holds across recording resamples and halves, a direct tap sweep confirms its first step (equalizer length changes the correlation between the two equalizer outputs), and under added noise
HCF loses GMI with short equalizers and carrier-phase-recovery windows where SMF does not, as interventions replayed on the learned graphs predict. The graph learner also recovers the withheld timing-recovery position, unlike masked per-node regressions. For HCF receivers, this points to sweeping the equalizer length and carrier-phase-recovery window while monitoring the equalizer-output correlation and the recovered-phase variance. These conclusions are specific to the tested links and receiver.

\end{document}